\documentclass[11pt]{article}
\usepackage{PRIMEarxiv}
\usepackage[utf8]{inputenc}
\usepackage[T1]{fontenc}
\usepackage{mathptmx}
\usepackage[scaled=0.92]{helvet}
\usepackage{courier}
\usepackage{microtype}
\usepackage{amsmath,amssymb}
\usepackage{booktabs}
\usepackage{multirow}
\usepackage{array}
\usepackage{graphicx}
\usepackage{xurl}
\usepackage{xcolor}
\usepackage[inline]{enumitem}
\usepackage{caption}
\usepackage{subcaption}
\usepackage[numbers,sort&compress]{natbib}
\usepackage{tikz}
\usetikzlibrary{arrows.meta,positioning,shapes.geometric,calc,fit,backgrounds}
\usepackage{hyperref}
\usepackage[nameinlink,capitalise]{cleveref}

\hypersetup{pdftitle={Seeing the Fields: Interactive HTML Modules for Self-Study and a Flipped Electromagnetics Course},pdfauthor={Xuan-Quy Dao, Ngoc-Bich Le},colorlinks=true,linkcolor=blue!60!black,citecolor=blue!60!black,urlcolor=blue!60!black}
\newcommand{\doi}[1]{\href{https://doi.org/#1}{doi:\,\nolinkurl{#1}}}
\newcolumntype{L}[1]{>{\raggedright\arraybackslash}p{#1}}
\newcolumntype{C}[1]{>{\centering\arraybackslash}p{#1}}
\setlist{itemsep=2pt,topsep=3pt}
\definecolor{sky}{HTML}{0284C7}

\newcommand{\Univ}{Eastern International University}

\newif\ifhtmlgrades\htmlgradestrue
\newcommand{\TradN}{25}
\newcommand{\HtmlN}{27}
\newcommand{\TradMidMean}{74.6}
\newcommand{\TradMidSD}{19.6}
\newcommand{\TradMidMedian}{77.0}
\newcommand{\TradMidQOne}{63.0}
\newcommand{\TradMidQThree}{89.0}
\newcommand{\HtmlMidMean}{73.9}
\newcommand{\HtmlMidSD}{17.5}
\newcommand{\HtmlMidMedian}{79.0}
\newcommand{\HtmlMidQOne}{67.5}
\newcommand{\HtmlMidQThree}{86.5}
\newcommand{\HtmlMidNormalPrel}{=0.038}
\newcommand{\MidDiff}{\ensuremath{-}0.7}
\newcommand{\MidDiffLo}{\ensuremath{-}10.8}
\newcommand{\MidDiffHi}{9.4}
\newcommand{\MidWelchT}{\ensuremath{-}0.14}
\newcommand{\MidWelchDf}{48.2}
\newcommand{\MidWelchP}{0.889}
\newcommand{\MidMWP}{0.819}
\newcommand{\MidG}{\ensuremath{-}0.04}
\newcommand{\MidGLo}{\ensuremath{-}0.58}
\newcommand{\MidGHi}{0.51}
\newcommand{\MidCliff}{\ensuremath{-}0.04}
\newcommand{\TradFinMean}{62.1}
\newcommand{\TradFinSD}{16.8}
\newcommand{\TradFinMedian}{60.0}
\newcommand{\TradFinQOne}{54.0}
\newcommand{\TradFinQThree}{75.0}
\newcommand{\HtmlFinMean}{64.4}
\newcommand{\HtmlFinSD}{17.7}
\newcommand{\HtmlFinMedian}{68.0}
\newcommand{\HtmlFinQOne}{57.2}
\newcommand{\HtmlFinQThree}{77.8}
\newcommand{\HtmlFinNormalPrel}{=0.049}
\newcommand{\FinDiff}{2.3}
\newcommand{\FinDiffLo}{\ensuremath{-}7.2}
\newcommand{\FinDiffHi}{11.4}
\newcommand{\FinWelchT}{0.47}
\newcommand{\FinWelchDf}{50.0}
\newcommand{\FinWelchP}{0.638}
\newcommand{\FinWelchPrel}{=0.638}
\newcommand{\FinMWP}{0.410}
\newcommand{\FinG}{0.13}
\newcommand{\FinGLo}{\ensuremath{-}0.42}
\newcommand{\FinGHi}{0.67}
\newcommand{\FinCliff}{0.13}
\newcommand{\TradExamMean}{68.4}
\newcommand{\TradExamSD}{16.6}
\newcommand{\TradExamMedian}{70.0}
\newcommand{\TradExamQOne}{58.5}
\newcommand{\TradExamQThree}{79.5}
\newcommand{\TradExamMin}{31.5}
\newcommand{\TradExamMax}{96.5}
\newcommand{\HtmlExamMean}{69.1}
\newcommand{\HtmlExamSD}{14.4}
\newcommand{\HtmlExamMedian}{71.0}
\newcommand{\HtmlExamQOne}{60.5}
\newcommand{\HtmlExamQThree}{80.8}
\newcommand{\HtmlExamMin}{34.0}
\newcommand{\HtmlExamMax}{89.5}
\newcommand{\ExamDiff}{0.8}
\newcommand{\ExamDiffLo}{\ensuremath{-}7.7}
\newcommand{\ExamDiffHi}{9.1}
\newcommand{\ExamWelchT}{0.18}
\newcommand{\ExamWelchDf}{47.7}
\newcommand{\ExamWelchP}{0.860}
\newcommand{\ExamWelchPrel}{=0.860}
\newcommand{\ExamMWP}{0.905}
\newcommand{\ExamMWPrel}{=0.905}
\newcommand{\ExamG}{0.05}
\newcommand{\ExamGLo}{\ensuremath{-}0.50}
\newcommand{\ExamGHi}{0.59}
\newcommand{\ExamCliff}{0.02}
\newcommand{\TradPass}{23}
\newcommand{\TradPassPct}{92.0}
\newcommand{\TradFinBelowPct}{24.0}
\newcommand{\HtmlPass}{25}
\newcommand{\HtmlPassPct}{92.6}
\newcommand{\HtmlFinBelowPct}{18.5}
\newcommand{\TradGap}{12.4}
\newcommand{\TradFinHighPct}{36.0}
\newcommand{\HtmlGap}{9.4}
\newcommand{\HtmlFinHighPct}{44.4}
\newcommand{\FisherOR}{1.09}
\newcommand{\FisherP}{1.000}
\newcommand{\FisherPrel}{=1.000}
\newcommand{\MDE}{0.79}

\title{Seeing the Fields: Interactive HTML Modules for\\ Self-Study and a Flipped Electromagnetics Course}
\author{Xuan-Quy Dao\\
	School of Engineering\\
	Eastern International University\\
	Ho Chi Minh City, Vietnam\\
	\texttt{quy.dao@eiu.edu.vn}
	\And
	Ngoc-Bich Le\\
	Faculty of Electronic Engineering\\
	Industrial University of Ho Chi Minh City\\
	Ho Chi Minh City, Vietnam\\
	\texttt{lengocbich@iuh.edu.vn}}

\begin{document}
\maketitle

\begin{abstract}
Electromagnetics asks undergraduates to reason about three-dimensional, time-varying vector fields that they cannot see. Interactive visualization and active learning are known to help, and a flipped classroom makes room for both, but the videos and readings that students often study before class cannot be manipulated and give no feedback. We address this gap with the HTML page as the unit of study: one file that opens in a browser and holds the theory, typeset equations, live simulations, worked examples, and a self-assessment quiz that explains every answer. Following this idea, we built an open portal of 45 interactive HTML modules aligned with a widely adopted textbook and used it to run an electromagnetics course as a flipped classroom, with the same pages serving self-study, class demonstration, and revision. In a quasi-experimental comparison with an earlier cohort taught by traditional lectures, midterm and final examination results showed no detectable difference (mean difference \ExamDiff{} points on a 100-point scale, 95\% confidence interval \ExamDiffLo{} to \ExamDiffHi). With cohorts this small, a moderate effect in either direction remains possible. The work shows how HTML lets an instructor give students a single place to see a field, change it, and test their understanding of it, at their own pace and without licences or installation. The modules are freely available at \url{https://xdao85.github.io/EM/en/index.html}.
\end{abstract}

\keywords{Electromagnetics education \and flipped classroom \and interactive simulation \and visualization \and self-directed learning \and HTML5 \and engineering education}

\section{Introduction}

Electromagnetics (EM) is central to the electrical engineering curriculum: antennas, microwave circuits, wireless communication, electric machines, and electromagnetic compatibility all rest on it. It is also one of the courses that students find hardest. Its objects are vector fields defined at every point of three-dimensional space, its tools are the gradient, divergence, and curl with the integral theorems that connect them, and the fields vary in time as well as in space. None of this can be seen directly, and even after instruction, students in calculus-based courses answered fewer than half of the questions on a standard concept survey correctly \citep{maloney2001}.

Two lines of evidence show how teaching can respond. The first concerns interactive visualization of phenomena that students cannot see, which can improve on traditional instruction \citep{dori2005,wieman2008,rutten2012}. The second concerns active learning, which improves examination performance and reduces failure rates in STEM courses \citep{freeman2014,prince2004,hake1998}. The flipped classroom makes room for it by moving the first contact with new content to the time before class \citep{bishop2013,abeysekera2015}. Meta-analyses report a positive effect of flipping on achievement, small in engineering (Hedges' $g=0.289$) \citep{lohew2019} and moderate across disciplines ($g=0.50$) \citep{strelan2020}.

A frequently reported challenge of flipped courses is that students come to class inadequately prepared \citep{akcayir2018}. The material they are asked to prepare with is part of the problem. A survey of the research defines the flipped classroom by video lectures and practice problems as homework and interactive group activities in class \citep{bishop2013}. A video, like an assigned reading, cannot be manipulated and does not respond to the student; for EM in particular, a video of an instructor drawing field lines is still a picture of somebody else's mental model. Existing interactive material does not close this gap: the EM simulations that accompany our textbook are a supplement to it, on web pages of their own \citep{ulabymodules}, and interactive textbook platforms such as Runestone cover computing courses \citep{ericson2020}. Before class, students need material that lets them \emph{manipulate} the fields themselves, check their understanding immediately, and study at their own pace, on whatever device they own.

HTML meets these needs in one format. A single HTML page can hold explanation, typeset mathematics, interactive simulation, worked examples, and a quiz with feedback. Keeping these parts together is intended to reduce the split attention of moving between slides, PDF notes, and separate software, following the principle that related sources should be physically integrated \citep{chandler1992,mayer2009}. The page runs in the browser that every student already has, with no licence and no installation, and the instructor can project the same page in class. Generative AI (GenAI), which can be used to create educational content \citep{kasneci2023} and whose potential impact on engineering education is under discussion \citep{johri2023}, made a whole collection of such pages feasible in our case for a single instructor, the first author.

This paper reports the design and classroom use of 45 HTML modules for five core topics of a widely adopted EM textbook, the eighth edition of Ulaby and Ravaioli's \emph{Fundamentals of Applied Electromagnetics} \citep{ulaby2020}. We produced the modules by converting the instructor's existing LaTeX lecture notes into interactive HTML with a GenAI model, Claude Opus 5.5 \citep{claudeopus}, and the instructor reviewed every one.

The limits of videos and readings shape the design of the modules. The evaluation asks a broader question: how the whole package, modules plus flipping, compares with the traditional lecture format in which the course was taught before. A comparison of HTML modules with videos or readings inside a flipped course is a next step (\cref{sec:conclusion}). We address two research questions (RQs):
\begin{description}[leftmargin=1.1cm,font=\normalfont\bfseries]
\item[RQ1] How can interactive HTML modules be designed to support visualization, interaction, and self-directed study in an electromagnetics course, and how can they be embedded in a flipped classroom?
\item[RQ2] Do the midterm and final examination scores of a cohort taught with the HTML modules in a flipped format differ from those of a cohort taught in the traditional lecture format?
\end{description}

The paper makes three contributions:
\begin{enumerate}[label=(\roman*)]
\item Single-file HTML modules give students one page on which they can read, manipulate, check, and self-test each topic of an EM course. We show this for a whole course with an open, textbook-aligned set of 45 modules and explain which benefit for the learner each HTML feature is designed to provide (\cref{sec:modules}, \cref{tab:benefits,tab:inventory}).
\item One set of HTML modules can carry a complete flipped cycle, from self-study before class through prediction and problem solving in class to revision afterwards (\cref{sec:flipped}).
\item In an initial quasi-experimental comparison with small cohorts ($N=\HtmlN$ and $N=\TradN$), examination scores of the HTML-flipped cohort and of an earlier cohort taught by traditional lectures show no detectable difference on the midterm or the final examination (\cref{sec:results}, \cref{tab:grades}).
\end{enumerate}

\section{Background and related work}\label{sec:related}

\subsection{Seeing and manipulating electromagnetic fields}
EM combines abstract mathematics with physical quantities that cannot be observed directly. Students must reason about fields as functions of position and time, choose a coordinate system that fits the geometry, and read operators such as $\nabla\cdot$ and $\nabla\times$ as physical statements. The Conceptual Survey of Electricity and Magnetism (CSEM), given to more than 5000 introductory physics students at 30 institutions, indicated a number of student difficulties in electricity and magnetism \citep{maloney2001}. Ainsworth's analysis of multiple representations explains part of the difficulty: learners find it hard to translate between representations \citep{ainsworth2006}, which in EM include equations, field plots, and numerical values, and may need support in relating them.

Interactive visualization offers this support. The MIT TEAL studio combined desktop experiments, simulations, and three-dimensional field visualizations with collaborative problem solving, and it lowered the failure rate in introductory electromagnetism and produced larger conceptual gains than lectures \citep{dori2005}. Interactive simulations such as PhET can motivate students to engage with scientific content and to learn from that engagement \citep{wieman2008}. Reviews report that simulations can enhance traditional instruction \citep{rutten2012} and discuss instructional support as a way to overcome the problems that learners meet in simulation-based discovery learning \citep{dejong1998}. For EM, however, the available tools sit apart from the text that students study. The interactive modules that accompany the textbook \citep{ulabymodules} are separate from the lecture material and are typically limited to one phenomenon each, and MATLAB offers flexibility at the cost of licences and programming overhead for students.

\subsection{Pre-class material in the flipped classroom}
The separation matters most when students study alone, as they do before a flipped class. In a flipped classroom, students first meet new content before class, and class time is used for active, collaborative work \citep{bishop2013}. Abeysekera and Dawson argue on theoretical grounds that flipping might improve motivation and help manage cognitive load \citep{abeysekera2015}. Lo and Hew's meta-analysis of ten years of flipped engineering courses found an improvement in achievement (95\% confidence interval (CI) for $g$ 0.165 to 0.414), which was larger when instructors opened class with a brief review, and named self-paced learning among the most frequently reported benefits \citep{lohew2019}. The meta-analysis across disciplines found a moderate positive effect \citep{strelan2020}. Flipping has also been reviewed for higher education in general \citep{oflaherty2015} and for engineering, where much of the research documents course designs and shares preliminary findings and student feedback \citep{karabulut2018}. Because class time builds on what students have done alone, the pre-class material has to guide their study without an instructor present.

\subsection{Self-directed learning, retrieval practice, and engagement}
Research on self-study indicates what better pre-class material should do. Self-regulated learners plan, monitor, and evaluate their own learning \citep{zimmerman2002}, so the material should tell them what they do and do not know. Retrieval practice, in which learners answer questions instead of re-reading, improves long-term retention \citep{roediger2006}. The ICAP framework (interactive, constructive, active, passive) predicts that learning improves as engagement moves from passive to active, constructive, and interactive \citep{chi2014}. Watching a video is passive. Moving a slider after making a prediction is active and can become constructive.

\subsection{HTML as a format for learning material}
HTML can meet these requirements in a single document, because browsers typeset equations \citep{cervone2012} and run interactive content on laptops and phones without installation \citep{whatwgHTML}. Interactive web-native textbooks already use these possibilities. Runestone serves free interactive ebooks, mainly for computing \citep{ericson2020}, and in a study of an introductory C++ lesson, interactive web-native content produced larger learning gains than static web content \citep{edgcomb2014}. Such books are read on a hosted service and follow their own text. The modules described here are single files that need no application server, only a browser and an internet connection for shared libraries (\cref{sec:modules}); they follow the notes and textbook of an existing EM course, and they are built around field simulations.

A companion study examined the format itself \citep{dao2026html}. On a 12-criterion capability rubric applied to slides, LaTeX/PDF, MATLAB, Jupyter notebooks, and HTML, rated by the first author and, except for Jupyter, also by 12 lecturers, HTML was the only rated format that combined content integration, real-time interaction, and cross-platform access, although other formats led on single criteria. In a small survey of engineering students who had used demonstration pages ($n=19$ after screening of 28 responses), students reported that the pages linked equations with simulations, and 74\% preferred them to separate files, while they rated usability as marginal.

Until recently the barrier to such pages was development effort. Large language models can help to create educational content and course materials \citep{kasneci2023,lo2023,qadir2023} and can write program code from a natural-language description \citep{chen2021}, although their output must be checked because it can contain plausible but wrong content \citep{ji2023hallucination}. The companion study describes an instructor-controlled workflow for building and verifying the pages and tests it on 18 separate tasks from six courses. The present paper adds what that study does not cover: a complete module set for one course, a flipped design built on it, and examination results from its use in class.

\section{The interactive electromagnetics modules}\label{sec:modules}

\subsection{What HTML offers the learner}\label{sec:benefits}
Reviews of media research find no learning benefit from any specific delivery medium, and reported gains may reflect differences in instructional method \citep{clark1983}. In our view, HTML is valuable for learning because it brings methods that are known to work, and that other formats keep apart, onto the page where the student is already reading. \Cref{tab:benefits} links each feature of HTML that we rely on to its use in the modules and to the benefit it is designed to provide.

\begin{table}[t]
\centering
\caption{HTML features, their use in the 45 modules, and the learning benefit each is designed to provide.}
\label{tab:benefits}
\footnotesize
\begin{tabular}{L{3.3cm}L{5.5cm}L{6.0cm}}
\toprule
What HTML makes possible & Use in the modules & Benefit for the student \\
\midrule
Text, mathematics, graphics, and code in one file & Theory, equations, simulations, worked examples, and quiz share one page & Attention stays on the topic and is not split between slides, notes, and software \citep{chandler1992,mayer2009} \\
\addlinespace
Graphics that respond to input & 401 sliders and 170 canvases; in 19 modules, objects such as charges, probes, and surfaces can also be dragged on the canvas & Study becomes active: the student predicts, changes the field, and sees the outcome \citep{chi2014,wieman2008} \\
\addlinespace
Linked, live representations & Field picture, numerical read-outs, and closed-form result update together & Support in translating between picture, number, and equation \citep{ainsworth2006} \\
\addlinespace
Scripted feedback & 270 quiz items, each explained as soon as it is answered & Retrieval practice, and a signal of what to study again \citep{roediger2006,zimmerman2002} \\
\addlinespace
Storage in the browser & Progress tracker and private notes & Planning and monitoring of one's own study, with no data leaving the device \citep{zimmerman2002} \\
\addlinespace
Open standard, run by any modern browser \citep{whatwgHTML} & Deep links; no application server, account, licence, or installation & Study at one's own pace, on a laptop or a phone \citep{lohew2019} \\
\bottomrule
\end{tabular}
\end{table}

A recorded lecture can explain Gauss's law, a PDF can state it, and a MATLAB script can compute the flux, but the student has to connect the three. In an HTML module the law, the surface that the student drags, the computed flux, and the question that tests the idea are on the same page. The rest of this section describes how the modules use the format for visualization, interaction, and self-study.

\subsection{Scope and structure}
\begin{figure}[t]
\centering
\includegraphics[width=0.92\linewidth]{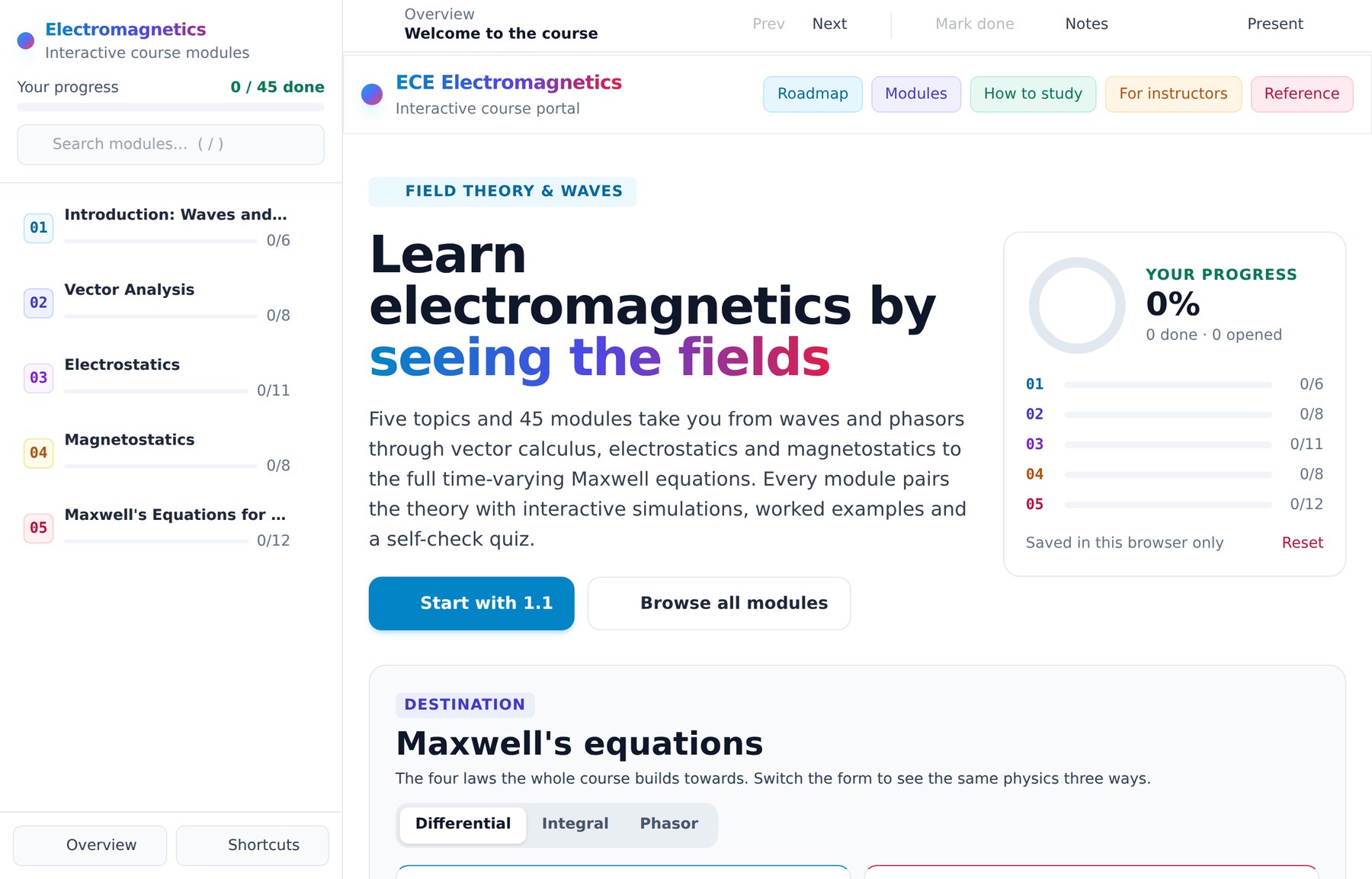}
\caption{Course portal. The sidebar lists the five topics and 45 modules with per-topic progress; the toolbar provides previous/next navigation, \emph{Mark done}, private \emph{Notes}, and a \emph{Present} mode for class. The welcome page explains how to study a module and gives a quick reference of constants and relations. Progress and notes are stored only in the student's browser.}
\label{fig:portal}
\end{figure}

The portal (\url{https://xdao85.github.io/EM/en/index.html}, in English and Vietnamese) covers Chapters 1 and 3--6 of the course textbook \citep{ulaby2020} in 45 modules (\cref{tab:inventory}); transmission lines (Chapter 2) are not part of this course. The portal lists the modules by topic and adds navigation, progress tracking, private notes, and a Present mode for class (\cref{fig:portal}). Every module is a single HTML file that holds its own text, simulations, and quiz. It loads typesetting (MathJax), styling, and icons from public content-delivery networks, so an internet connection is needed. A module can be opened from a learning management system, sent by e-mail, or stored locally.

\begin{table}[t]
\centering
\caption{Inventory of the 45 HTML modules by topic.}
\label{tab:inventory}
\small
\begin{tabular}{L{6.6cm}ccccc}
\toprule
Topic (textbook chapter \citep{ulaby2020}) & Modules & Sliders & Canvases & Quiz items & Size (kB) \\
\midrule
1 Introduction: waves and phasors (Ch.~1) & 6 & 41 & 19 & 36 & 312 \\
2 Vector analysis (Ch.~3) & 8 & 41 & 15 & 48 & 711 \\
3 Electrostatics (Ch.~4) & 11 & 114 & 64 & 66 & 735 \\
4 Magnetostatics (Ch.~5) & 8 & 101 & 37 & 48 & 537 \\
5 Time-varying fields (Ch.~6) & 12 & 104 & 35 & 72 & 698 \\
\midrule
Total & 45 & 401 & 170 & 270 & 2\,994 \\
\bottomrule
\end{tabular}

\smallskip
\parbox{0.92\linewidth}{\footnotesize Sliders, canvases, and quiz items were counted in the HTML source of the published English portal on 29 December 2026; file sizes are rounded.}
\end{table}

All modules share one internal structure, so students learn to navigate a module only once:
\begin{enumerate}[label=(\arabic*)]
\item \emph{Concept overview.} The governing law in its differential and integral forms, with each symbol and unit explained (e.g., $\nabla\cdot\mathbf{D}=\rho_\mathrm{v}$ and $\oint_S \mathbf{D}\cdot d\mathbf{s}=Q$ for Gauss's law).
\item \emph{Interactive explorers.} One to four simulations in which students change parameters with sliders or, in some modules, drag charges, conductors, observation points, or surfaces, and watch the field, its numerical read-outs, and the closed-form result update in real time.
\item \emph{Worked examples.} Textbook-style problems whose numbers can be checked against the simulation read-outs.
\item \emph{Self-assessment quiz.} Six multiple-choice questions, each with an explanation shown immediately after the answer, and a running score.
\end{enumerate}

Notation, the order of sections, and the style of the examples follow the textbook, so students can move between the two. The textbook is also used at many other universities (\cref{app:syllabi} lists 24 course syllabi), where modules that follow it could be reused.

\subsection{Designing for visualization}
\begin{figure}[t]
\centering
\begin{subfigure}[t]{0.49\linewidth}\centering
\includegraphics[width=\linewidth]{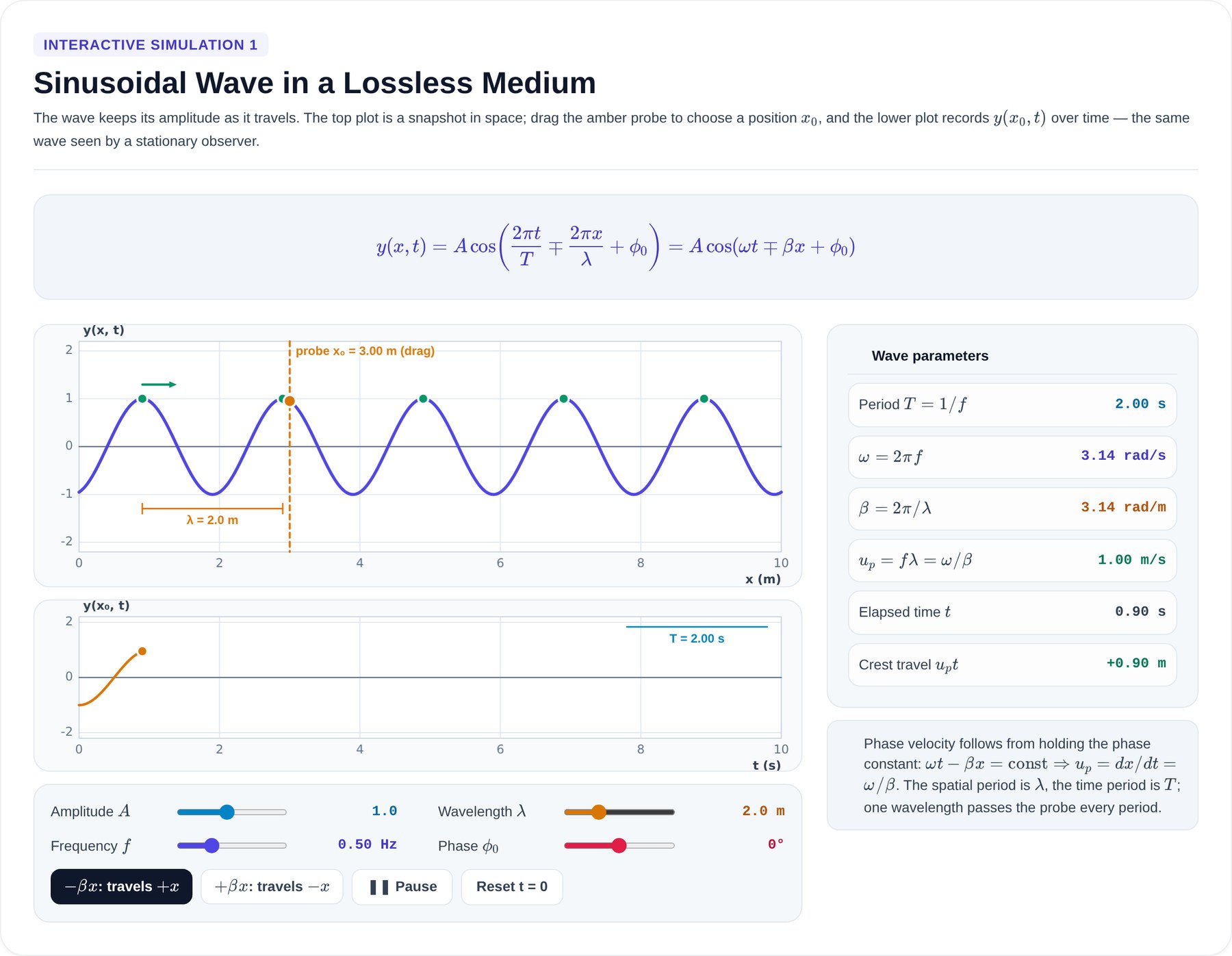}
\caption{Travelling wave (Topic 1): snapshot in space and time record at a draggable probe.}\label{fig:sim-wave}
\end{subfigure}\hfill
\begin{subfigure}[t]{0.49\linewidth}\centering
\includegraphics[width=\linewidth]{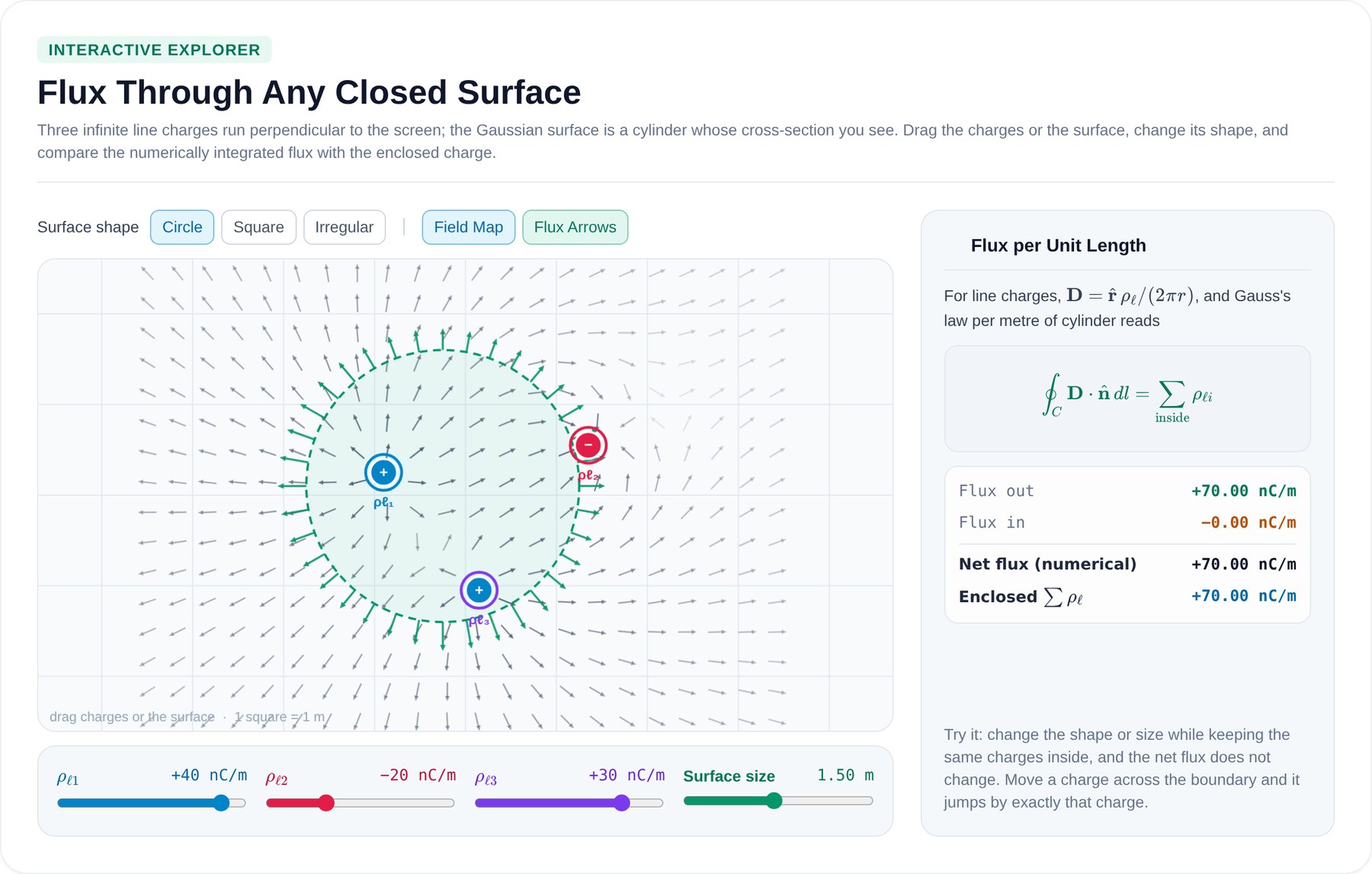}
\caption{Gauss's law (Topic 3): for line charges, the numerical flux per unit length through a draggable surface equals the enclosed charge per unit length.}\label{fig:sim-gauss}
\end{subfigure}\\[6pt]
\begin{subfigure}[t]{0.49\linewidth}\centering
\includegraphics[width=\linewidth]{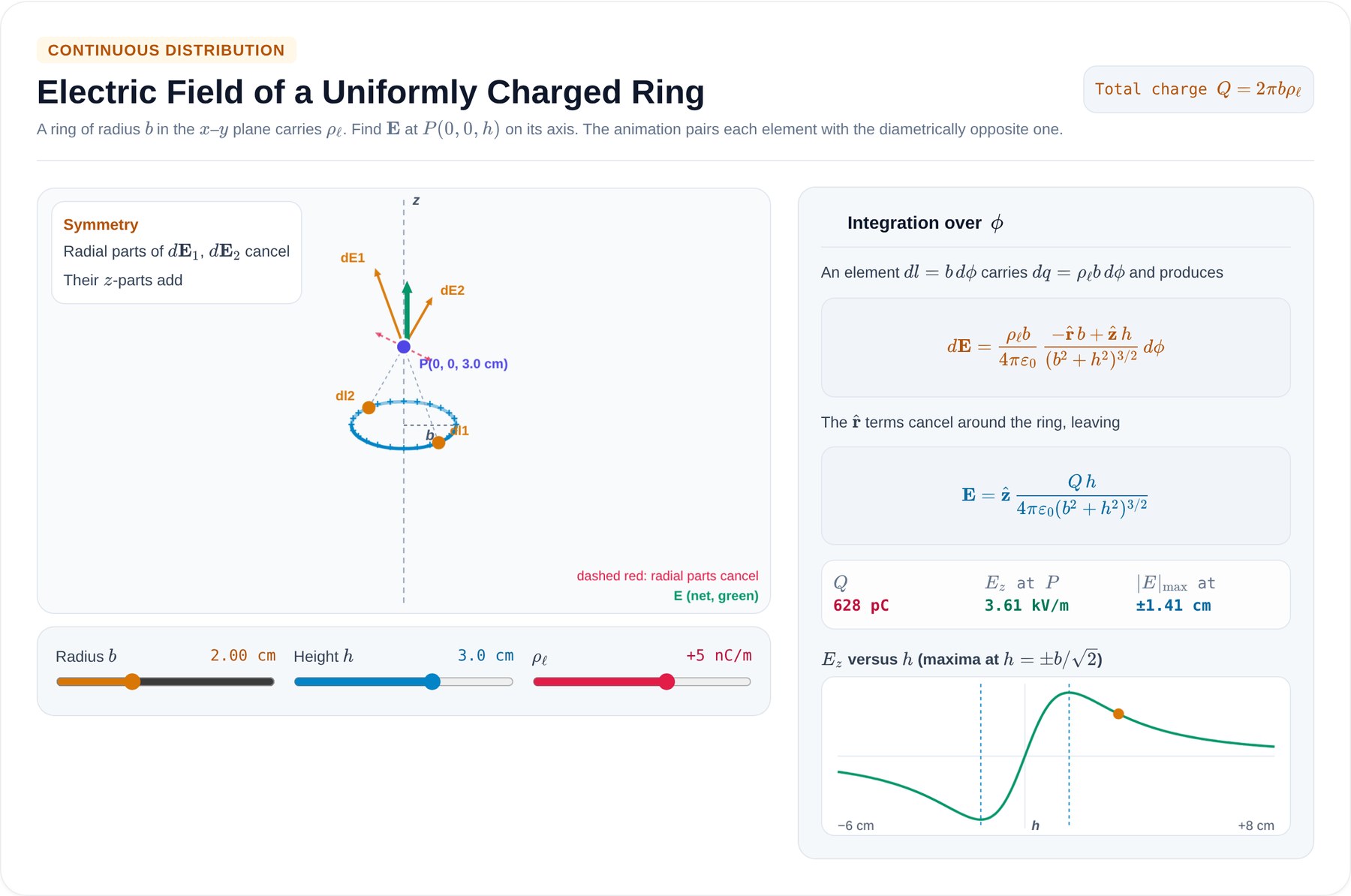}
\caption{Charged ring (Topic 3): paired elements show why radial components cancel; $E_z(h)$ plot.}\label{fig:sim-ring}
\end{subfigure}\hfill
\begin{subfigure}[t]{0.49\linewidth}\centering
\includegraphics[width=\linewidth]{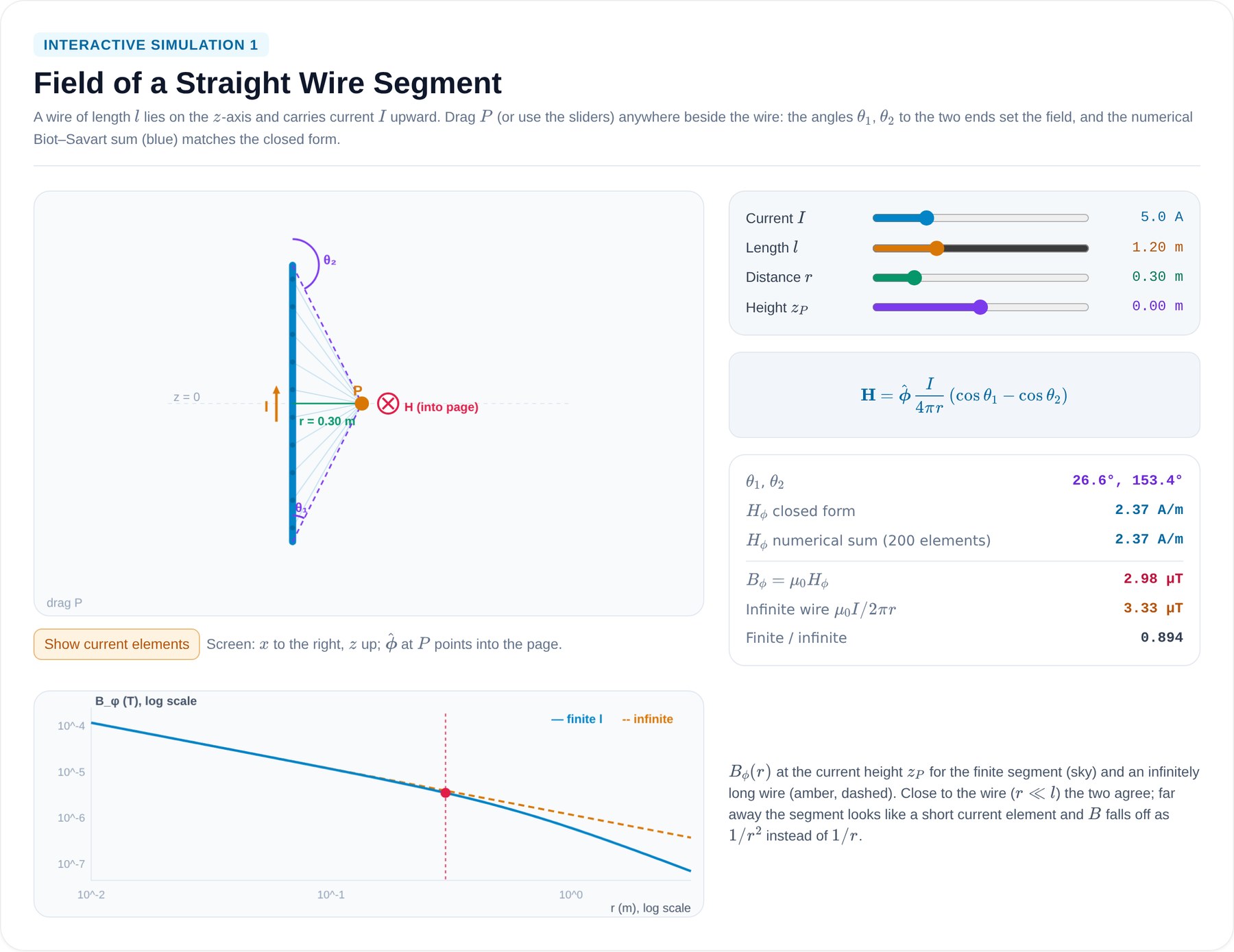}
\caption{Biot--Savart law (Topic 4): numerical sum versus closed form for a finite wire.}\label{fig:sim-biot}
\end{subfigure}
\caption{Examples of interactive explorers. Each combines a manipulable visualization, the governing equation, and live numerical read-outs.}
\label{fig:sims}
\end{figure}

The first design goal was to make the fields visible and to show each quantity in several linked representations (\cref{fig:sims}). Vector fields are drawn as arrow maps in which length and colour encode magnitude. The gradient, divergence, curl, and Laplacian modules overlay the value of the operator on the field it acts on, and the module on coordinate systems renders the Cartesian, cylindrical, and spherical bases in three dimensions. Time-varying quantities are animated. A travelling wave appears both as a snapshot in space and as a time record at a probe point that the student can drag (\cref{fig:sim-wave}), and the induction modules animate loops, moving bars, and generators.

Wherever a closed-form result exists, the page shows it beside the value computed by the simulation. For a finite wire, for example, the Biot--Savart sum over 200 current elements sits next to $H_\phi = I(\cos\theta_1-\cos\theta_2)/(4\pi r)$ (\cref{fig:sim-biot}), and students can check for themselves that the formula and the picture describe the same field. Following the contiguity principle \citep{mayer2009}, equations, plots, and controls are placed side by side.

\subsection{Designing for interaction}
Once a field is visible, the second goal was to move students from watching to doing \citep{chi2014}. The welcome page asks them to \emph{predict, then simulate}: before moving a slider, a student should say what will happen, because ``a wrong prediction is the most useful moment of the lesson.'' The explorers are built so that such predictions can be tested. In the explorer for Gauss's law (\cref{fig:sim-gauss}), students drag three line charges and reshape the Gaussian surface. The numerically integrated flux per unit length changes, apart from small integration error, only when a charge crosses the boundary, which is what the law states. In the charged-ring module (\cref{fig:sim-ring}), an animation pairs diametrically opposite elements to show why the radial components cancel, and a plot of $E_z(h)$ lets students find where $|E_z|$ peaks, at $h=\pm b/\sqrt{2}$, before they derive it. Every interaction shows up at once in the field picture and in numbers that students can compare with their own hand calculations.

\subsection{Designing for self-study}
\begin{figure}[t]
\centering
\includegraphics[width=0.78\linewidth]{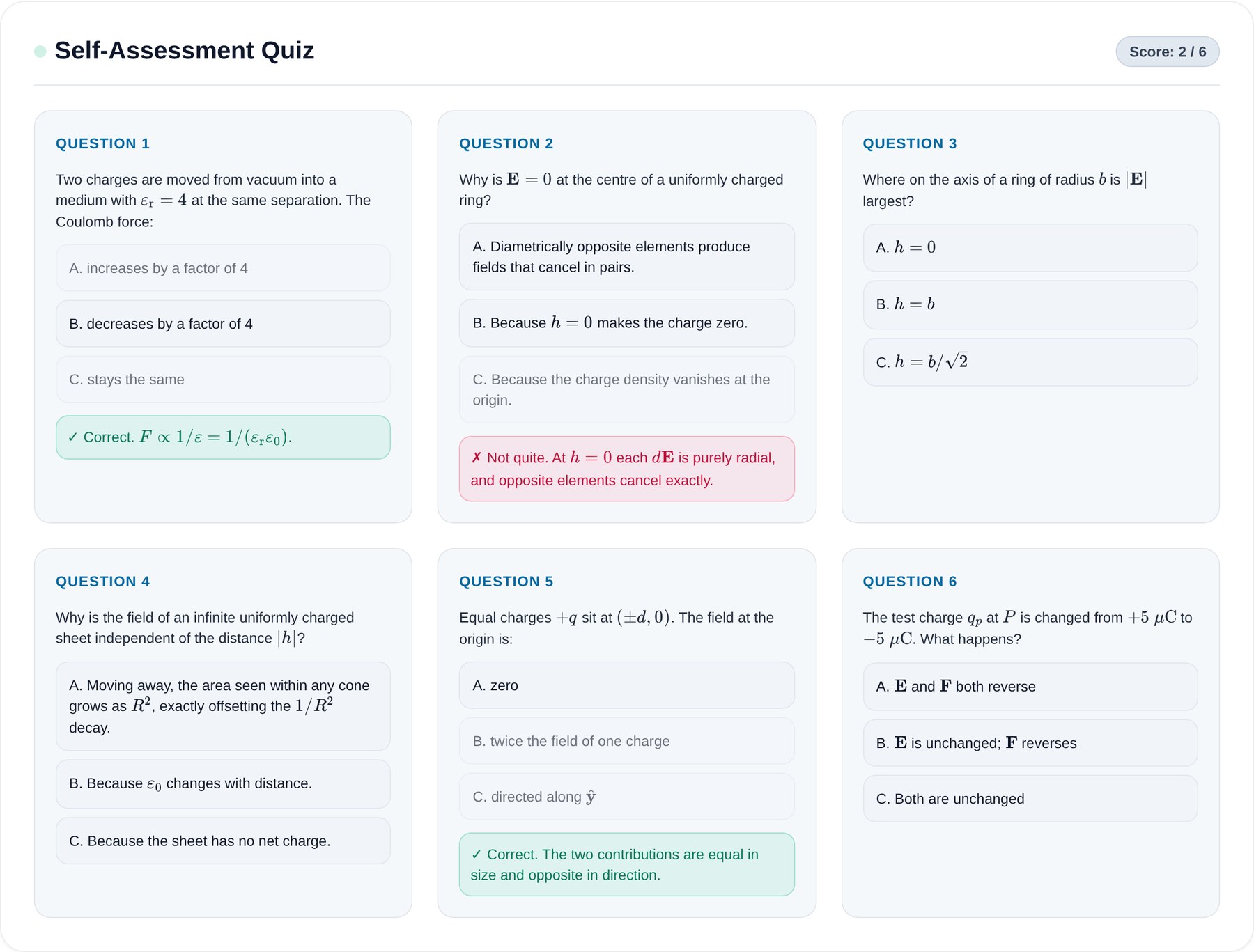}
\caption{Self-assessment quiz at the end of a module (Coulomb's law). Explanations are shown immediately for correct and incorrect answers, and the running score supports self-monitoring.}
\label{fig:quiz}
\end{figure}

The third goal was to let students learn without the instructor present, as a flipped course requires. Four features support the planning, monitoring, and evaluation cycle of self-regulated learning \citep{zimmerman2002}. First, every module ends with a quiz (\cref{fig:quiz}) that explains each answer immediately, whether it was right or wrong, so students practise retrieval \citep{roediger2006} and learn which parts need another look. Second, students mark a module as done, and the portal shows their progress per topic and overall (\cref{fig:portal}). Third, a notes panel stores private notes for each module and exports them all as one Markdown file for revision. Fourth, students control the pace: they can pause an animation, repeat a simulation with other parameters, and return to any module through a deep link.

The welcome page sets out a four-step study routine: read the idea; predict, then simulate; work the examples; and take the quiz and mark the module done. In the flipped design, this routine is what ``preparing for class'' means.

\subsection{Development and quality control}
The modules grew out of the course's existing material. The instructor had taught the course from LaTeX lecture notes that follow the textbook, and Claude Opus 5.5 \citep{claudeopus} converted the LaTeX for each section into an HTML module. It kept the derivations, equations, notation, and worked examples of the notes and added the interactive simulations, the visualizations, and the self-assessment quiz that the instructor requested. The model also produced the portal.

The instructor reviewed and revised every page. The review checked the physics and the notation against the textbook, compared the simulation read-outs with the closed-form result wherever one is shown, and checked each quiz answer and its explanation. Because GenAI output can contain plausible but incorrect content \citep{ji2023hallucination}, no module was released without this review. The general workflow is described in our companion study \citep{dao2026html}.

\section{Flipped design}\label{sec:flipped}

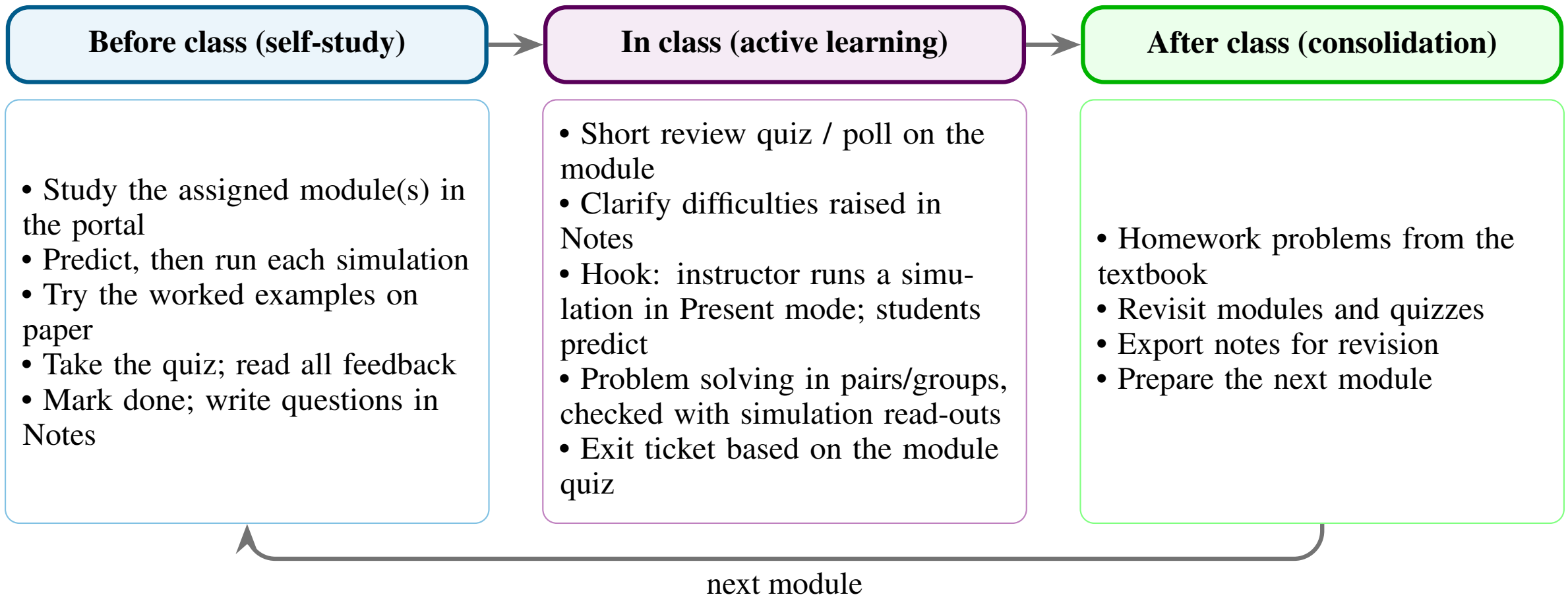
\begin{figure}[t]
\centering
\begin{tikzpicture}[
  node distance=0.55cm and 0.5cm,
  phase/.style={rectangle, rounded corners=6pt, draw=#1!70!black, fill=#1!8, very thick, minimum width=4.8cm, minimum height=0.75cm, font=\bfseries\small},
  box/.style={rectangle, rounded corners=4pt, draw=#1!50, fill=white, text width=4.5cm, minimum height=4.25cm, align=left, font=\footnotesize, inner sep=5pt, anchor=north},
  arr/.style={-{Stealth[length=3mm]}, very thick, draw=black!55}]
\node[phase=sky] (p1) {Before class (self-study)};
\node[box=sky] (b1) at ([yshift=-0.15cm]p1.south) {%
\textbullet\ Study the assigned module(s) in the portal\\
\textbullet\ Predict, then run each simulation\\
\textbullet\ Try the worked examples on paper\\
\textbullet\ Take the quiz; read all feedback\\
\textbullet\ Mark done; write questions in Notes};
\node[phase=violet, right=0.55cm of p1] (p2) {In class (active learning)};
\node[box=violet] (b2) at ([yshift=-0.15cm]p2.south) {%
\textbullet\ Short review quiz / poll on the module\\
\textbullet\ Clarify difficulties raised in Notes\\
\textbullet\ Hook: instructor runs a simulation in Present mode; students predict\\
\textbullet\ Problem solving in pairs/groups, checked with simulation read-outs\\
\textbullet\ Exit ticket based on the module quiz};
\node[phase=green, right=0.55cm of p2] (p3) {After class (consolidation)};
\node[box=green] (b3) at ([yshift=-0.15cm]p3.south) {%
\textbullet\ Homework problems from the textbook\\
\textbullet\ Revisit modules and quizzes\\
\textbullet\ Export notes for revision\\
\textbullet\ Prepare the next module};
\begin{scope}[on background layer]
\node[fit=(p1)(b1), inner sep=3pt] (f1) {};
\node[fit=(p2)(b2), inner sep=3pt] (f2) {};
\node[fit=(p3)(b3), inner sep=3pt] (f3) {};
\end{scope}
\draw[arr] (p1.east) -- (p2.west);
\draw[arr] (p2.east) -- (p3.west);
\draw[arr, rounded corners=8pt] (b3.south) -- ++(0,-0.35) -| node[pos=0.25, below, font=\footnotesize] {next module} (b1.south);
\end{tikzpicture}
\caption{Cycle of the flipped design used with the HTML modules. The welcome page of the portal states the same pattern for students (study routine) and instructors (hook, theory, check, exit ticket).}
\label{fig:cycle}
\end{figure}

Because an HTML module works for a student alone and on a projector, the same page can serve every phase of a flipped course. The HTML-flipped cohort followed the cycle in \cref{fig:cycle} for each module or group of modules.

\paragraph{Before class.} Students received the deep link to the module(s) for the next session. They were asked to follow the four-step routine and to bring the questions they had noted in the portal.

\paragraph{In class.} Sessions opened with a short review of the pre-class module, as recommended by \citet{lohew2019}. The instructor then projected the module in Present mode, posed a question, asked students to predict the outcome, and ran the simulation. The derivation was revisited only where the predictions revealed misconceptions. Most of the time went to textbook problems solved in pairs or small groups, with the simulation read-outs used to check numerical answers. Each session closed with an exit ticket based on the module quiz.

\paragraph{After class.} Students completed homework problems and used the modules and their notes for revision before the tests.

\paragraph{Comparison: traditional delivery.} The traditional cohort covered the same five topics in lecture format: the instructor presented the theory with slides and the board, worked examples in class, and assigned homework. Both cohorts were taught by the same instructor from the same syllabus and textbook.

\section{Method}\label{sec:method}

\subsection{Design and participants}
To answer RQ2, we used a quasi-experimental, non-equivalent-groups design with a historical comparison cohort \citep{shadish2002}. Two groups of students who took the course at \Univ{} were compared. The \emph{traditional} cohort ($N=\TradN$) was taught earlier, without the modules, and the \emph{HTML-flipped} cohort ($N=\HtmlN$) was taught with the modules and the flipped design. One student in the traditional cohort who took the course twice was counted once, with the later attempt. The researchers did not assign students to cohorts, and we did not compare their prior achievement.

\subsection{Measures}
The outcomes were the midterm and final examination scores, each on a 0--100 scale, and their unweighted mean, called the combined exam score below. The examinations had a similar structure in both cohorts. A score of 50, the pass mark of the course, was used as a descriptive threshold for the combined exam score; official pass decisions also include formative coursework, which was not analysed. The scores were recorded in the university's academic system as part of normal teaching, and results are reported without names or student numbers.

\subsection{Analysis}
Each outcome was summarized by mean, standard deviation (SD), median, and interquartile range, and each distribution was checked for normality with the Shapiro--Wilk test. The groups were compared with Welch's $t$-test \citep{welch1947}, which does not assume equal variances \citep{delacre2017}, and with the Mann--Whitney $U$ test \citep{mann1947} as a distribution-free check. Effect sizes were Hedges' $g$ \citep{hedges1981} with a 95\% CI and Cliff's $\delta$ \citep{cliff1993}. A bootstrap 95\% CI (10\,000 resamples) was computed for the mean difference, and the share of students with a combined exam score of at least 50 was compared with Fisher's exact test. The analysis was scripted (\texttt{tools/compare\_groups.py}), and the script regenerates every number, table, and figure in \cref{sec:results}.

\section{Results}\label{sec:results}

\begin{table}[t]
\centering
\caption{Midterm and final examination scores of the traditional and HTML-flipped cohorts (0--100 scale).}
\label{tab:grades}
\small
\begin{tabular}{lcc}
\toprule
 & Traditional & HTML-flipped \\
\midrule
$N$ & \TradN & \HtmlN \\
\midrule
\multicolumn{3}{l}{\textit{Midterm}}\\
\quad Mean (SD) & \TradMidMean{} (\TradMidSD) & \HtmlMidMean{} (\HtmlMidSD) \\
\quad Median [Q1, Q3] & \TradMidMedian{} [\TradMidQOne, \TradMidQThree] & \HtmlMidMedian{} [\HtmlMidQOne, \HtmlMidQThree] \\
\quad Difference [95\% CI] & \multicolumn{2}{c}{\MidDiff{} [\MidDiffLo, \MidDiffHi]} \\
\quad Welch $t$ ($df$), $p$ & \multicolumn{2}{c}{\MidWelchT{} (\MidWelchDf), \MidWelchP} \\
\quad Mann--Whitney $p$ & \multicolumn{2}{c}{\MidMWP} \\
\quad Hedges' $g$ [95\% CI]; Cliff's $\delta$ & \multicolumn{2}{c}{\MidG{} [\MidGLo, \MidGHi]; \MidCliff} \\
\midrule
\multicolumn{3}{l}{\textit{Final examination}}\\
\quad Mean (SD) & \TradFinMean{} (\TradFinSD) & \HtmlFinMean{} (\HtmlFinSD) \\
\quad Median [Q1, Q3] & \TradFinMedian{} [\TradFinQOne, \TradFinQThree] & \HtmlFinMedian{} [\HtmlFinQOne, \HtmlFinQThree] \\
\quad Difference [95\% CI] & \multicolumn{2}{c}{\FinDiff{} [\FinDiffLo, \FinDiffHi]} \\
\quad Welch $t$ ($df$), $p$ & \multicolumn{2}{c}{\FinWelchT{} (\FinWelchDf), \FinWelchP} \\
\quad Mann--Whitney $p$ & \multicolumn{2}{c}{\FinMWP} \\
\quad Hedges' $g$ [95\% CI]; Cliff's $\delta$ & \multicolumn{2}{c}{\FinG{} [\FinGLo, \FinGHi]; \FinCliff} \\
\midrule
\multicolumn{3}{l}{\textit{Combined exam score (mean of the two)}}\\
\quad Mean (SD) & \TradExamMean{} (\TradExamSD) & \HtmlExamMean{} (\HtmlExamSD) \\
\quad Median [Q1, Q3] & \TradExamMedian{} [\TradExamQOne, \TradExamQThree] & \HtmlExamMedian{} [\HtmlExamQOne, \HtmlExamQThree] \\
\quad Difference [95\% CI] & \multicolumn{2}{c}{\ExamDiff{} [\ExamDiffLo, \ExamDiffHi]} \\
\quad Welch $t$ ($df$), $p$ & \multicolumn{2}{c}{\ExamWelchT{} (\ExamWelchDf), \ExamWelchP} \\
\quad Mann--Whitney $p$ & \multicolumn{2}{c}{\ExamMWP} \\
\quad Hedges' $g$ [95\% CI]; Cliff's $\delta$ & \multicolumn{2}{c}{\ExamG{} [\ExamGLo, \ExamGHi]; \ExamCliff} \\
\midrule
Combined exam score $\geq 50$, $n$ (\%) & \TradPass{} (\TradPassPct) & \HtmlPass{} (\HtmlPassPct) \\
\quad Fisher's exact OR, $p$ & \multicolumn{2}{c}{\FisherOR, \FisherP} \\
\bottomrule
\end{tabular}

\smallskip
\parbox{0.75\linewidth}{\footnotesize Differences are HTML-flipped minus traditional, computed before rounding. The CI of the mean difference is a bootstrap interval. Q1, Q3: first and third quartiles; OR: odds ratio. The HTML-flipped midterm and final scores departed from normality (Shapiro--Wilk $p\HtmlMidNormalPrel$ and $p\HtmlFinNormalPrel$; $p$-values of the other four distributions are not listed), and their medians lie above their means, as in a distribution with a longer lower tail. The Mann--Whitney tests gave the same conclusions as the $t$-tests.}
\end{table}

\begin{figure}[t]
\centering
\includegraphics[width=\linewidth]{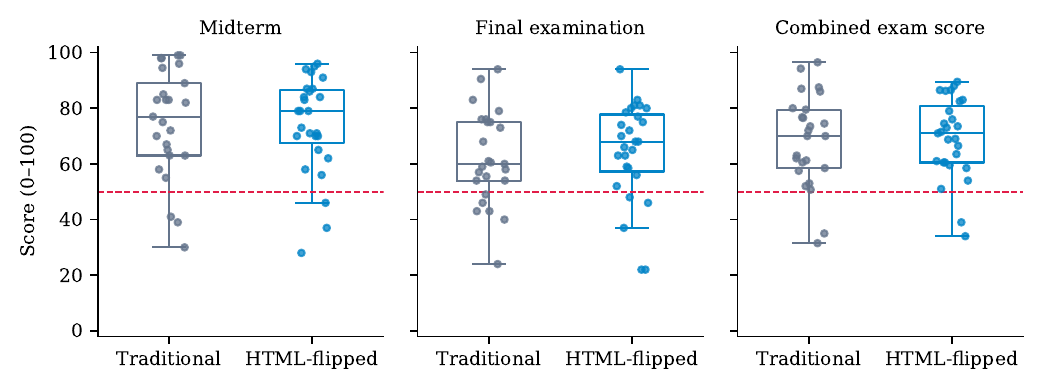}
\caption{Distribution of midterm, final, and combined exam scores in the two cohorts. The combined exam score is the mean of midterm and final. Dashed line: score of 50.}
\label{fig:grades}
\end{figure}

The two cohorts obtained almost the same examination results (\cref{tab:grades,fig:grades}). The mean combined exam score was \HtmlExamMean{} (SD \HtmlExamSD) in the HTML-flipped cohort and \TradExamMean{} (SD \TradExamSD) in the traditional cohort, with medians of \HtmlExamMedian{} and \TradExamMedian. The difference of \ExamDiff{} points has a 95\% bootstrap CI from \ExamDiffLo{} to \ExamDiffHi{} (Welch $t(\ExamWelchDf)=\ExamWelchT$, $p\ExamWelchPrel$; Mann--Whitney $p\ExamMWPrel$), and the effect size is negligible: Hedges' $g=\ExamG$ [\ExamGLo, \ExamGHi], Cliff's $\delta=\ExamCliff$. Combined exam scores ranged from \HtmlExamMin{} to \HtmlExamMax{} in the HTML-flipped cohort and from \TradExamMin{} to \TradExamMax{} in the traditional cohort. In both cohorts, all but two students reached a combined exam score of 50 (\HtmlPassPct\% and \TradPassPct\%; Fisher's exact $p\FisherPrel$).

The two examinations taken separately give the same picture. Midterm scores were essentially equal (\HtmlMidMean{} against \TradMidMean; $g=\MidG$ [\MidGLo, \MidGHi]). Final examination scores were \FinDiff{} points higher in the HTML-flipped cohort (\HtmlFinMean{} against \TradFinMean; $g=\FinG$ [\FinGLo, \FinGHi], $p\FinWelchPrel$), a difference within chance; every Welch and Mann--Whitney comparison in \cref{tab:grades} has $p\geq\FinMWP$.

Beyond the outcomes defined in \cref{sec:method}, three exploratory contrasts, which were not tested, describe the same scores. In the HTML-flipped cohort, a smaller share of students scored below 50 on the final (\HtmlFinBelowPct\% against \TradFinBelowPct\%), a larger share scored 70 or more (\HtmlFinHighPct\% against \TradFinHighPct\%), and the drop from midterm to final was smaller (\HtmlGap{} points against \TradGap).

\section{Discussion}\label{sec:discussion}

\paragraph{What HTML brings to learning (RQ1).} The modules show how one HTML page can turn findings from the learning sciences into things a student does. The first benefit is that fields become visible and manipulable: every abstract law comes with a picture that responds to the student and with numbers that tie the picture to the closed-form result. The second is that the modules give students something to do when they study alone. With \emph{predict, then simulate}, students have a reason to think before they manipulate, which is meant to move pre-class study from passive reading or viewing to active and constructive engagement \citep{chi2014}. The third is that students can steer their own learning. Self-regulated learners monitor their own progress towards their goals \citep{zimmerman2002}. In the modules, immediate quiz feedback, progress tracking, and notes give students signals for this monitoring that a recorded lecture on its own does not provide.

These benefits rest on the integration of related sources \citep{chandler1992,mayer2009} described in \cref{sec:benefits}. This integration is also what lets the modules be embedded in a flipped classroom, the second half of RQ1. In the cycle of \cref{sec:flipped} (\cref{fig:cycle}), students study a module and take its quiz before class, predict the outcome of its simulations and check their problem solutions against its read-outs in class, and return to it for revision after class. The page travels unchanged from the student's phone to the classroom projector, so pre-class and in-class activities refer to the same visual objects.

\paragraph{Achievement (RQ2).} Students who learned with the HTML modules in a flipped format obtained examination results that did not differ detectably from those of students taught by lectures: the mean combined exam score differed by less than one point, and the CI for $g$ (\ExamGLo{} to \ExamGHi) includes zero. The pooled effects of flipping reported for engineering ($g=0.289$) \citep{lohew2019} and across disciplines ($g=0.50$) \citep{strelan2020} also lie inside this interval, as does a moderate loss, so the data neither confirm nor exclude effects of that size and do not establish that the two formats are equivalent. Inadequate preparation before class is a commonly reported challenge of flipping \citep{akcayir2018}. If poorly prepared students had fallen far behind, we would expect more low scores in the HTML-flipped cohort; we saw no sign of this in the examination scores.

Examination scores are also a narrow measure of what the modules were designed to change. The modules aim at a visual and conceptual understanding of fields. In our judgement, a survey of conceptual knowledge such as the CSEM \citep{maloney2001} would measure the conceptual part more directly than course examinations.

\paragraph{Implications for instructors.} HTML modules can be adopted piecemeal. An instructor who does not wish to flip a course can still project a module in class or assign it for revision, and students need only the link. Because the modules follow the textbook used in the syllabi we reviewed (\cref{app:syllabi}), they could fit other courses that use it. Instructors with their own notes could try the same route from LaTeX to HTML, provided that they check every page before release. In our judgement, the main cost of a flipped design is making sure that students prepare. Opening each class with a brief review of the pre-class material is worthwhile: in a meta-analysis of flipped engineering courses, the effect on achievement was larger when instructors did so \citep{lohew2019}.

\section{Limitations}\label{sec:limitations}

The comparison of examination scores is quasi-experimental. The two cohorts differ in time and possibly in prior preparation, for which we have no baseline measure. The HTML modules were introduced together with the flipped design, so the comparison measures the whole package and cannot separate the contributions of the two \citep{shadish2002}. In particular, it does not test HTML modules against videos or readings as pre-class material, which would require two flipped cohorts. The cohorts are also small: with $N=\TradN$ and $N=\HtmlN$, only effects of about $g\geq\MDE$ are detected with 80\% power at $\alpha=0.05$ \citep{cohen1988}, so a moderate effect of the size reported in meta-analyses could have gone undetected.

The setting adds further limits. The examinations had a similar structure in both cohorts, but we did not calibrate their difficulty. The modules have so far been used only in the course of the instructor who developed them and taught both cohorts; this keeps the instructor constant but may introduce expectancy effects. For the development of the modules, we do not report the prompts, the numerical tolerances used for the read-outs, the number of errors corrected, or the time the review took. One student in the traditional cohort is represented by a second attempt at the course, which may raise that cohort's scores. Finally, achievement is the only outcome. The portal tracks progress only locally, so we have no objective measure of how much each student used the modules or prepared before class. The learning benefits in \cref{tab:benefits} are therefore the design rationale of the modules, supported by the cited research; this study did not measure engagement or conceptual understanding.

\section{Conclusion and future work}\label{sec:conclusion}

This paper set out to give EM students material that they can manipulate and learn from on their own. Single-file HTML modules provide it in any modern browser (\cref{sec:benefits}). An open set of 45 modules shows that the format can cover a whole course, and because the modules follow a textbook that is used at many universities (\cref{app:syllabi}), other instructors can adopt them one at a time. The same modules carried a complete flipped cycle, before, during, and after class.

On the midterm and final examinations, the HTML-flipped and traditional cohorts showed no detectable difference (Hedges' $g=\ExamG$, with a wide 95\% CI of \ExamGLo{} to \ExamGHi). Whether the modules improve the conceptual understanding they were designed for is the next question. Future work will
\begin{enumerate*}[label=(\roman*)]
\item use a common concept inventory such as the CSEM \citep{maloney2001} as a pre/post-test in both formats;
\item add optional, privacy-preserving usage logging to relate module use to examination scores;
\item replicate the study with more cohorts and instructors, a baseline measure of prior achievement, and a flipped comparison group that prepares with videos or readings; and
\item extend the portal to transmission lines, plane-wave propagation, and antennas.
\end{enumerate*}

\section*{Data and code availability}
The course portal with all 45 modules is freely available at \url{https://xdao85.github.io/EM/en/index.html}, with a Vietnamese version at \url{https://xdao85.github.io/EM/vi/index.html}. The anonymized examination scores (no names or student numbers) and the analysis script (\texttt{tools/compare\_groups.py}) are available from the first author on request.

\section*{Use of generative AI}
The 45 HTML modules and the course portal were generated with Claude Opus 5.5 (Anthropic) \citep{claudeopus} by converting the first author's existing LaTeX lecture notes into HTML and adding the interactive simulations and quizzes. The first author reviewed all physics, mathematics, simulations, and quiz items before the modules were used in teaching and takes full responsibility for their content.

\bibliographystyle{unsrtnat}
\bibliography{references}

\clearpage
\appendix
\crefalias{section}{appendix}

\section{Electromagnetics syllabi surveyed}\label{app:syllabi}

To find courses that could reuse the modules, we collected 24 EM course syllabi that use the textbook \citep{ulaby2020} through web searches (\cref{tab:syllabi}). The textbook is required in 21 of the syllabi and a reference in the other three. Of the 24 universities, 21 appear in the QS World University Rankings 2027 \citep{qs2027}.

\begin{table}[h]
\centering
\caption{Use of Ulaby's \emph{Fundamentals of Applied Electromagnetics} \citep{ulaby2020} in 24 EM course syllabi, ordered by QS World University Rankings 2027 \citep{qs2027}.}
\label{tab:syllabi}
\footnotesize
\begin{tabular}{rL{5.3cm}L{5.4cm}cc}
\toprule
QS 2027 & University & Course & Role & Edition \\
\midrule
45 & Northwestern University & EE 340 Electromagnetics & T & 6th \\
51 & University of Michigan & EECS 230 Electromagnetics I & T & 7th \\
92 & University of Washington & EE 361 Applied Electromagnetics & T & 6th \\
111 & University of Southampton & ELEC2311 Applied Electromagnetism & R & -- \\
137 & University of California, Davis & EEC 130A Introductory Electromagnetics I & T & 8th/7th \\
142 & Georgia Institute of Technology & ECE 4350 Applied Electromagnetics & T & -- \\
158 & University of York & ELE00057I Electromagnetism & R & -- \\
172 & Arizona State University & EEE 241 Electromagnetic Engineering I & T & -- \\
228 & University of Florida & EEL 3472 Fundamentals of Electromagnetic Fields & T & -- \\
266 & Singapore University of Technology and Design & 30.102 Electromagnetics \& Applications & T & -- \\
313 & University of Arizona & ECE 381A Introductory Electromagnetics & T & 8th \\
468 & Stony Brook University & ESE 520 Applied Electromagnetics & R & -- \\
533 & University of Utah & ECE/CS 3300 Fundamentals of Electromagnetics & T & -- \\
546 & Florida State University & EEL 3472 Electromagnetic Fields I & T & 6th \\
659 & Florida International University & EEL 4410 Introduction to Fields and Waves & T & -- \\
701 & University of Tennessee, Knoxville & ECE 341 Electromagnetic Fields & T & 6th/7th \\
1001--1200 & University of Texas at Arlington & EE 3407 Engineering Electromagnetics & T & 7th \\
1001--1200 & Mississippi State University & ECE 3313 Electromagnetics I & T & 8th \\
1201--1400 & University of Toledo & EECS 3720 Electromagnetics II & T & 8th \\
1201--1400 & Florida Atlantic University & EEL 3470 Electromagnetic Field \& Waves & T & -- \\
1201--1400 & Portland State University & ECE 331 Engineering Electromagnetics I & T & 7th \\
n.r. & Texas A\&M University--Texarkana & EE 345 Introduction to Electromagnetic Theory & T & 8th \\
n.r. & Montana State University & EE 334 Electromagnetic Theory I & T & 5th \\
n.r. & Singapore University of Social Sciences & ENG205 Fundamentals of Applied Electromagnetics & T & 8th \\
\bottomrule
\end{tabular}

\smallskip
\parbox{0.92\linewidth}{\footnotesize T: required textbook; R: reference or recommended; n.r.: not ranked. Edition as cited in the syllabus (--: not stated). The syllabi are a convenience sample of courses that use the textbook, found through web searches.}
\end{table}

\end{document}